---

# DESIGNING AN SME-ADAPTED DATA MATURITY ASSESSMENT FRAMEWORK

**Antony Pradervand,** Haute école spécialisée de Suisse occidentale

**Abstract**

Small and medium-sized enterprises (SMEs) increasingly rely on data to support operational efficiency and managerial decision-making, yet data initiatives often develop in a fragmented manner without a comprehensive view of organisational capabilities. Although data maturity models are frequently proposed to address this issue, many are poorly suited to SME contexts, as they assume enterprise-level governance or rely on quantitative scoring mechanisms that reduce interpretability and feasibility.

This paper proposes a data maturity assessment methodology explicitly adapted to SMEs. Based on a critical review of existing data and analytics maturity models, the approach structures assessment around four interrelated artefacts: an evaluation grid, generic maturity levels, a qualitative diagnostic method, and a roadmap logic. Data maturity is conceptualised as an organisational capability state rather than a performance metric.

The contribution is methodological, enhancing interpretive validity and SME applicability through explicit application guidance, while avoiding false precision.

# 1. Introduction

Small and medium-sized enterprises (SMEs) increasingly engage in data-related initiatives to support operational efficiency and managerial decision-making (Aditya Rahman et al., 2019; Mittal et al., 2018).These initiatives often develop incrementally through isolated projects or ad hoc data usage rather than through a coordinated data strategy, leading over time to fragmented capabilities, unclear responsibilities, and uneven data use across the organisation (Yigit Ozkan & Spruit, 2020).

To bring structure to such initiatives, organisations frequently rely on data maturity models, which aim to assess capabilities and guide development. The literature proposes numerous data, analytics, and digital maturity models structured around predefined dimensions and staged maturity levels (Mittal et al., 2018; Bohórquez & Herrera, 2022). However, comparative reviews highlight persistent limitations in their applicability to SMEs. Many models implicitly assume enterprise-scale governance, formalised roles, extensive documentation, or advanced analytical infrastructures that exceed SME resource and coordination capacities (Yigit Ozkan & Spruit, 2020; Qin & Xu, 2025). In addition, the widespread use of scoring, composite indices, or weighted aggregation introduces false precision and interpretive opacity when applied to organisations characterised by informal and tacit practices (Papazoglou et al., 2024; Müller-Stein et al., 2025).

As a result, SMEs face a methodological gap: while structured self-assessment of data maturity is widely recognised as valuable, existing assessment frameworks often fail to provide diagnostically credible, feasible, and interpretable guidance when transposed to SME realities (Pratama et al., 2018; Aditya Rahman et al., 2019).

The objective of this paper is to design and justify a data maturity assessment methodology explicitly adapted to SME contexts, prioritising interpretive validity, methodological clarity, and feasibility rather than measurement or benchmarking. The paper proposes an integrated framework consisting of : a data maturity evaluation grid, generic maturity levels, a qualitative diagnostic method, and a roadmap approach. Its contribution is methodological rather than empirical: it offers an SME-adapted approach to data maturity assessment that responds to recurring critiques of over-formalisation, enterprise bias, and false precision in existing maturity models (Spruit & Pietzka, 2015; Limpeeticharoenchot et al., 2022; Knoflach et al., 2025).

The paper's design orientation is consistent with a Design Science Research (DSR) paradigm, in which the goal is to produce useful artefacts grounded in rigorous analysis of a problem rather than to test empirical hypotheses (Hevner et al., 2004).

# 2. Data Maturity Models: Critical Review and SME Limitations

## 2.1. Review of Existing Data and Analytics Maturity Models

Data maturity models originate from organisational maturity models. These conceptualise maturity as an organisational capability state that represents increasing intentionality, coordination, and control rather than as a performance outcome or measurable variable (Spruit

& Pietzka, 2015; Knoflach et al., 2025; Limpeeticharoenchot et al., 2022). From this perspective, maturity models function primarily as structuring devices that support diagnosis and developmental reasoning rather than measurement or optimisation, with maturity levels intended to capture coherent patterns of practice rather than marginal performance differences (Müller-Stein et al. 2025).

Within the data and analytics domain, the literature offers a wide variety of data, analytics, and business intelligence maturity models developed across academic, consulting, and practitioner communities. Comparative reviews highlight convergence around recurring dimensions—such as strategy, governance, data quality, architecture, analytics capabilities, and people-related factors—as well as staged progression structures, commonly spanning three to five maturity levels (Bohórquez & Herrera, 2022; Mittal et al., 2018; Yigit Ozkan & Spruit, 2020).

Beyond the academic literature, practitioner-origin frameworks such as CMMI-DMM (CMMI Institute, 2014) and DAMA-DMBOK (DAMA International, 2017) have become de facto references in the field. Although widely adopted, these frameworks share the core structural assumptions critiqued below — enterprise-scale governance, extensive documentation requirements, and staged scoring — and are therefore discussed collectively through the methodological limitations they exemplify rather than model by model.

Despite this convergence, closer analysis reveals substantial heterogeneity in conceptual depth, diagnostic intent, and methodological rigor, a finding also highlighted in comparative reviews of data and analytics maturity models (Yigit Ozkan & Spruit, 2020; Bohórquez & Herrera, 2022; see Appendix A). Many widely cited models embed prescriptive assumptions about “advanced” practices, often equating higher maturity with the adoption of sophisticated analytics techniques, enterprise data platforms, or formalised governance bodies (Qin & Xu, 2025). Such assumptions implicitly privilege large organisations and risk transforming maturity models into normative blueprints rather than diagnostic frameworks (Müller-Stein et al., 2025).

Another recurring characteristic is the widespread use of quantitative scoring mechanisms, including weighted dimensions, aggregated indices, and numerical maturity scores (Bohórquez & Herrera, 2022; Papazoglou et al., 2024). While these mechanisms may create an appearance of objectivity, methodological critiques consistently note that they obscure interpretive assumptions and encourage benchmarking behaviours that maturity models were not designed to support (Limpeeticharoenchot et al., 2022; Solar et al., 2014). Comparative studies further indicate that many models provide limited justification for their dimensional structures or level definitions, relying instead on incremental recombination of existing models rather than principled abstraction grounded in organisational capability theory (Yigit Ozkan & Spruit, 2020).

## 2.2. Methodological and SME-Related Limitations of Existing Models

When applied to SMEs, the limitations of existing data maturity models become particularly pronounced. SME-focused studies consistently report that models developed with large organisations in mind tend to overestimate governance capacity, assume role specialisation that does not exist, and rely on documentation practices that are uncommon in smaller firms, often resulting in misleadingly low maturity assessments or infeasible recommendations (Aditya Rahman et al., 2019; Pratama et al., 2018).

A central challenge lies in the implicit formalisation bias embedded in many models. Indicators of maturity are frequently tied to explicit artefacts—such as documented strategies, formal governance bodies, or dedicated data roles— despite evidence that in SMEs strategic intent and coordination are often enacted through informal managerial routines rather than codified structures (Pratama et al., 2018). When such informal but effective practices are discounted, maturity assessments risk conflating organisational size and formality with capability development.

Beyond formalisation bias, existing models raise broader concerns regarding assessment burden, interpretive opacity, and conceptual circularity, particularly in SME contexts. Survey-heavy instruments, indicator proliferation, and embedded best-practice prescriptions collectively undermine diagnostic feasibility, interpretive transparency, and the methodological separation between assessment and improvement planning (Limpeeticharoenchot et al., 2022; Mick et al., 2024). These recurring limitations are synthesised in Table 1, which summarises the dominant structural weaknesses of existing data maturity models when transposed to SME contexts.

| | Description | Framework response |
| --- | --- | --- |
| **Enterprise bias** | Assumption of formal governance and specialised roles, leading to misclassification of informal but effective practices | Dimensions and levels designed independently of role specialisation or formal governance structures |
| **Formalisation bias** | Reliance on documented strategies and procedures, resulting in underestimation of effective maturity | Ceiling rule explicitly accommodates informal equivalent practices; maturity requires coordination, not documentation |
| **Quantification bias** | Use of scoring, weighting, and aggregated indices, creating false precision and low interpretability | Fully qualitative diagnostic; no scoring, aggregation, or composite indices at any stage |
| **Diagnostic burden** | Long surveys and indicator-heavy tools, reducing feasibility and assessment validity | Lightweight facilitated process; minimal time investment and no formal instrumentation required |
| **Artefact circularity** | Embedding prescriptions within diagnosis, undermining interpretive clarity | Strict separation of evaluation grid, diagnostic method, and roadmap into independent artefacts |

***Table 1 : Structural limitations of existing data maturity models in SME contexts.***

Taken together, these limitations point to a structural gap: while data maturity models are abundant, robust SME-adapted assessment frameworks remain scarce. Addressing this gap requires rethinking how maturity dimensions, levels, diagnostic mechanisms, and roadmap logic are designed and articulated rather than incrementally modifying existing models.

# 3. Design of an SME-Adapted Data Maturity Framework

## 3.1. Design Principles and Artefact Decomposition

In response to the limitations identified in Section 2, the proposed approach adopts a design-oriented decomposition of data maturity assessment into four interrelated artefacts: an evaluation grid defining assessment dimensions, a set of generic maturity levels, a qualitative diagnostic method, and a roadmap logic. This decomposition is methodologically deliberate: collapsing conceptualisation, assessment, and prescription into a single artefact increases risks of circular reasoning and opaque assumptions (Müller-Stein et al., 2025). Artefact separation allows each component to be justified independently while preserving coherence (Knoflach et al., 2025). Consistent with the Design Science Research paradigm (Hevner et al., 2004), the four artefacts were derived through iterative abstraction from the methodological limitations synthesised in Table 1: each artefact was designed to neutralise one or several of these limitations while maintaining independent justification and minimal overlap with the others. The correspondence between identified limitations and design responses — already summarised in the right-hand column of Table 1 — thus constitutes the explicit design rationale of the framework rather than an ex-post commentary.

The framework is guided by three principles. First, maturity is conceptualised as an organisational capability state rather than a technological or performance outcome (Spruit & Pietzka, 2015). Organisational maturity is understood here as the degree to which data-related practices are intentionally coordinated, consistently enacted, and coherently aligned with organisational purpose — independently of their degree of formalisation. Second, the framework prioritises qualitative interpretability and therefore relies on observable practices and organisational artefacts rather than aggregated scores. Third, design choices are calibrated to SME contexts, reflecting limited role specialisation, informal coordination, and incremental change capacity (Pratama et al., 2018). Conceptualising maturity as a capability state also implies a view of how progression occurs. Movement from one level to the next is understood here through the lens of dynamic capabilities (Häring et al., 2023): level transitions reflect the gradual routinisation, coordination, and recombination of data-related practices rather than the acquisition of new technologies or roles. Concretely, progression is driven by three organisational mechanisms — repetition of ad hoc practices until they become recurring routines, explicit articulation of these routines into shared rules, and cross-dimensional alignment that stabilises them into coherent capability configurations. This mechanism-based reading clarifies why higher levels require coordination and coherence rather than formalisation, and why uneven progression across dimensions is analytically expected in SMEs.

## 3.2. Data Maturity Evaluation Grid (Dimensions)

The data maturity evaluation grid structures assessment along six organisational capability dimensions. The grid format is adopted because maturity models are intended to organise diagnostic attention rather than to rank organisations or compute composite scores (Limpeeticharoenchot et al., 2022; Knoflach et al., 2025). Each dimension is conceptually distinct, assessable without quantitative measurement, and applicable across SME contexts.

| | |
|---|---|
| **Data strategy and business coherence** | Coherence of data initiatives with business objectives |
| **Data governance and responsibility** | Role clarity and decision rights |
| **Data quality and management practices** | Consistency and reliability of operational data |
| **Data architecture and tooling adequacy** | Fitness-for-purpose data structures and tools |
| **Data usage and decision support** | Use of data in managerial and operational decisions |
| **People and data culture** | Skills, awareness, and attitudes toward data |

***Table 2 : Data maturity evaluation grid (dimensions)***

## 3.3. Generic Maturity Levels Definition

Complementing the evaluation grid, the framework adopts a four-level maturity structure applicable uniformly across all dimensions. The generic maturity levels and their associated organisational states are summarised in Table 3. The choice of four levels reflects a balance between analytical differentiation and cognitive manageability in qualitative assessment contexts (Yigit Ozkan & Spruit, 2020). Reviews suggest that additional levels may introduce artificial distinctions without improving diagnostic clarity, particularly in SME settings (Mick et al., 2024).

Maturity levels are defined as generic organisational states rather than as dimension-specific checklists. In this framework, development is conceptualised as increasing intentionality, structuration, and coherence rather than technological sophistication or optimisation (Spruit & Pietzka, 2015).

| Level | Label | Core organisational state |
|---|---|---|
| 1 | Fragmented | Reactive, informal, and uncoordinated practices |
| 2 | Emerging | Recurring practices with limited coordination |
| 3 | Structured | Explicitly defined and consistently applied practices |
| 4 | Integrated | Coherent, aligned, and actively managed practices |

***Table 3 : Generic data maturity levels***

# 4. Data Maturity Diagnostic Method

## 4.1. Qualitative Assessment Process

The qualitative diagnostic method helps assessors translate observed organisational practices into positions within the previously defined maturity levels, resulting in a dimension-level maturity profile rather than a numerical score. Consistent with this positioning, the diagnostic is conceived as an interpretive assessment artefact rather than a measurement or benchmarking instrument, and therefore does not rely on quantitative scoring or aggregation mechanisms.

The diagnostic process is structured as a qualitative, staged assessment designed to ensure interpretive consistency and traceability without relying on rigid instruments or questionnaires, which are widely criticised in SME settings (Yigit Ozkan & Spruit, 2020; Solar et al., 2014). The stages, their purposes, and expected outputs are summarised in Table 4.

| Stage | Purpose | Key outputs |
| --- | --- | --- |
| Scope confirmation | Anchor assessment in context | Agreed assessment perimeter |
| Evidence elicitation | Capture actual practices | Qualitative evidence corpus |
| Dimension interpretation | Assign maturity levels | Dimension-level maturity states |
| Consolidation & validation | Enhance plausibility | Validated maturity profile |

***Table 4 : Diagnostic process overview***

## 4.2. Validity, Consistency, and SME Feasibility Controls

Methodological rigour is ensured through a ceiling rule that governs level assignment when heterogeneous practices coexist within a dimension. Operationally, the rule proceeds in three steps. *First*, the assessor identifies, for each candidate level, the set of characteristic practices that define it. *Second*, a level is retained only if all of its applicable characteristic practices are consistently observed across the dimension's scope; isolated higher-level practices that are not yet coherently established do not elevate the assignment. *Third*, practices that are structurally inapplicable in a given SME context — such as a formal governance committee in a very small firm — are neutralised rather than treated as missing, provided the underlying capability is demonstrably enacted through informal equivalent means. The assigned level is the highest level satisfying these conditions. This procedure preserves non-compensatory consistency, mitigates formalisation bias (Mick et al., 2024), and makes maturity assignment reproducible across assessors by anchoring judgement in observable, convergent evidence rather than in documentation depth (Pratama et al., 2018). Section 4.3 illustrates the rule on the *Data governance and responsibility* dimension of a 35-person firm, where isolated informal coordination yields Level 2 despite the presence of an effective de facto data referent.

Dimension independence is preserved: heterogeneous maturity profiles are treated as analytically valid outcomes, and cross-dimension checks are used only for plausibility rather than aggregation (Yigit Ozkan & Spruit, 2020). Throughout the method, SME feasibility is enforced through assumptions of minimal time investment, limited role specialisation, and lightweight facilitation (Solar et al., 2014).

### 4.3. Illustrative Application Logic

In practice, the proposed framework would typically be applied through a facilitated self-assessment involving a small number of key organisational actors (e.g. management, operational leads, and data-responsible roles). The assessment begins with the definition of a shared diagnostic scope, followed by qualitative evidence elicitation through interviews or workshops focused on actual practices rather than formal documentation. Observed practices are then interpreted against the generic maturity levels for each dimension, resulting in a dimension-level maturity profile. This profile serves as an interpretive basis for identifying capability gaps and improvement axes, which are subsequently translated into a prioritised roadmap through the qualitative sequencing logic described in Section 6. This application logic illustrates how the framework supports reflective diagnosis and structured progression reasoning in SME contexts without requiring extensive data collection or formal auditing mechanisms.

To illustrate this logic concretely, consider a fictive 35-person firm operating in a business-to-business context, assessed through two workshops involving the general manager and two operational leads. On the *Data governance and responsibility* dimension, evidence elicitation reveals that data responsibilities are informally but consistently allocated — the same person systematically handles data quality issues and is recognised as the de facto reference by colleagues. However, no explicit decision rights exist, escalation paths are undefined, and the allocation has never been formalised or communicated beyond direct practice. Applying the ceiling rule, the dimension is assigned Level 2 (*Emerging*): recurring practices with limited coordination are clearly present, but the practices constitutive of Level 3 — explicitly defined responsibilities and consistent application across the organisation — are not yet coherently established. The isolated presence of an effective informal coordinator does not elevate the level, as it reflects individual initiative rather than organisational structuration.

Across the full assessment, the same firm presents a heterogeneous profile: Level 3 on *Data quality and management practices*, where operational data handling is disciplined and consistently applied; Level 2 on *Data usage and decision support*, where data informs some managerial decisions but without systematic framing; and Level 1 on *Data strategy and business coherence*, where no explicit link between data initiatives and business objectives has been articulated. This uneven profile — analytically valid and common in SME contexts — directly informs the identification of improvement axes and the sequencing logic of the roadmap, without aggregation or compensatory adjustment across dimensions.

## 5. Interpreting Maturity Results and Identifying Improvement Axes

### 5.1. Reading Maturity Profiles Across Dimensions

The output of the diagnostic method is a dimension-level maturity profile that expresses the dominant organisational state for each capability dimension against the generic maturity levels.

Interpretation is therefore pattern-based rather than aggregative: results are analysed as configurations of capabilities rather than as a single composite score (Yigit Ozkan & Spruit, 2020). Table 5 summarises the interpretive lenses used to analyse maturity profiles and identify improvement axes.

Interpretation avoids compensatory logic, whereby strengths in one area are allowed to offset weaknesses in another (Müller-Stein et al., 2025). In SME contexts, such aggregation is particularly misleading, as it may obscure structurally constraining deficiencies, for example when relatively advanced data usage coexists with fragmented governance (Limpeeticharoenchot et al., 2022; Pratama et al., 2018). Empirical studies further indicate that uneven capability development is common in SMEs and often results from opportunistic or project-driven evolution (Aditya Rahman et al., 2019; Bohórquez & Herrera, 2022).

Beyond methodological preferences, the need for explicit interpretation stems from the heterogeneity of data and analytics maturity models themselves. Systematic reviews highlight substantial variation in assessment dimensions, underlying assumptions, and evaluation mechanisms across existing models, limiting the comparability and standalone interpretability of maturity outputs (Al-Sai et al., 2023). In such contexts, maturity results cannot be treated as self-explanatory indicators but require structured sense-making to avoid reintroducing implicit normative assumptions or false objectivity. The interpretive stance adopted here therefore positions maturity profiles as analytical representations that gain meaning only through contextual reading, rather than as definitive assessments that can be directly translated into action.

## 5.2. Identification of Structural Gaps and Tensions

Interpretive analysis focuses on identifying structural gaps, defined as discrepancies between the observed maturity level of a dimension and the capability requirements implied by the next maturity level. These gaps are treated as diagnostic signals indicating where organisational coherence or stability may be at risk, rather than as immediate deficits to be corrected (Spruit & Pietzka, 2015).

In addition to dimension-specific gaps, the analysis examines cross-dimensional tensions that arise when maturity configurations appear theoretically fragile or organisationally unstable. Such configurations prompt re-examination of evidence and assumptions rather than automatic correction. Interpretation avoids normative judgements about ideal maturity profiles to prevent premature prescription (Qin & Xu, 2025).

| **Interpretive lens** | **Interpretive focus** | **Output** |
| --- | --- | --- |
| Dimension-level reading | Assign maturity based on prevailing practices per dimension | Dimension-level maturity profile |
| Vertical gap analysis | Compare observed practices with next-level capability requirements | Identified maturity gaps |
| Cross-dimensional coherence | Examine alignment and dependencies across dimensions | Structural tensions |
| Capability readiness | Distinguish stabilising vs. progression-enabling gaps | Improvement axes |

***Table 5 : Structured interpretation of data maturity diagnostic results***

Interpretation also plays a critical role in constraining and guiding subsequent prioritisation. In SME contexts, where maturity assessment is frequently conducted as a self-assessment exercise rather than as a consultant-led audit, insufficiently explicit interpretive guidance increases reliance on external expertise and exacerbates subjectivity in decision-making (Viloria-Núñez et al., 2022). By explicitly articulating how gaps and tensions are identified and read, the framework seeks to reduce interpretive ambiguity before prioritisation decisions are made. This design choice ensures that improvement axes emerge from a shared analytical understanding of organisational capability states, rather than from implicit preferences, benchmarking logic, or externally imposed best practices.

## 5.3. From Diagnostic Interpretation to Improvement Axes

The final interpretive step translates identified gaps and tensions into improvement axes, defined as abstract directions for capability reinforcement rather than as actions, projects, or technological solutions. This capability-level formulation aligns with dynamic capability perspectives, which emphasise that organisational improvement emerges through gradual reinforcement of underlying capabilities rather than through direct optimisation of tools or isolated practices (Häring et al., 2023). This translation provides a conceptual bridge between diagnosis and roadmap design while maintaining strict separation between assessment and implementation (Müller-Stein et al., 2025; Amaral & Peças, 2021).

Improvement axes target the capability requirements of the next maturity level, are formulated at an abstract organisational level to avoid embedding implementation assumptions and preserve non-compensatory consistency across dimensions. Sequencing and feasibility assessment are deliberately deferred to the roadmap approach in Section 6 to avoid reintroducing circularity between diagnosis and planning (Limpeeticharoenchot et al., 2022).

It is important to stress that improvement axes do not constitute action plans, projects, or investment decisions. Rather, they express abstract directions of capability reinforcement that delimit the scope of subsequent deliberation without embedding assumptions about tools, technologies, or organisational arrangements. This abstraction preserves the separation between assessment and implementation while enabling structured progression reasoning in the roadmap logic presented in the following section. Figure 1 synthesises the articulation between assessment artefacts, interpretive reasoning, and roadmap logic.

6 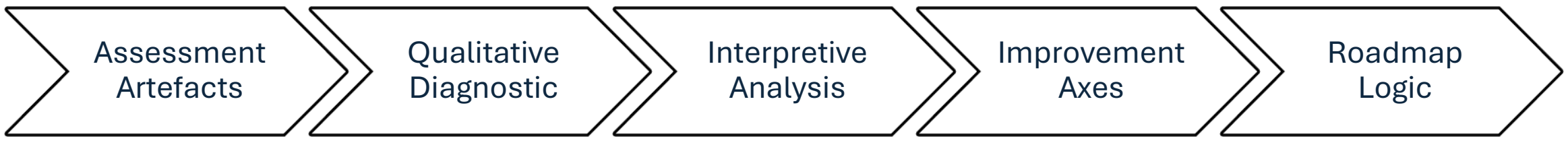

***Figure 1 From Data Maturity Assessment to Structured Developmental Reasoning***

# 6. Data Maturity Roadmap Approach for SMEs

## 6.1. Roadmap Design Principles and Phasing Logic

The data maturity roadmap is conceived as a design artefact that structures progression logic from diagnosed maturity states toward higher levels of organisational capability, without prescribing specific actions, solutions, or implementation plans. In line with design science foundations, the roadmap functions as a translation mechanism between diagnostic interpretation and managerial deliberation rather than as an execution programme or transformation blueprint (Knoflach et al., 2025; Limpeeticharoenchot et al., 2022).

Progression is structured as level-to-level movement within each dimension, preserving the semantics of maturity levels as cumulative capability states and avoiding aspirational leaps that exceed diagnosed readiness (Müller-Stein et al., 2025; Bohórquez & Herrera, 2022). Within each phase, the roadmap prioritises consolidation of capabilities required for the next maturity level before introducing additional or more complex practices, reflecting empirical evidence that premature sophistication undermines sustainability in SMEs with limited governance capacity (Aditya Rahman et al., 2019; Pratama et al., 2018). Multi-criteria approaches such as analytic hierarchy processes or fuzzy aggregation may enhance formal rigour but introduce data requirements, parameter sensitivity, and transparency constraints that are particularly problematic in SME self-assessment contexts (Pratama et al., 2018; Limpeeticharoenchot et al., 2022).

Parallel improvement is deliberately constrained in order to respect SME absorptive capacity and avoid implicit assumptions of enterprise-scale coordination or change management resources (Pratama et al., 2018; Krulčić et al., 2025). Roadmap phases are therefore logical rather than temporal constructs, with duration varying across organisations without altering the underlying sequencing logic.

## 6.2. Prioritisation and Sequencing Rules

Prioritisation within the roadmap is governed by explicit qualitative sequencing rules rather than by scoring, weighting, or optimisation mechanisms. This choice responds directly to methodological critiques of mechanically derived roadmaps that obscure managerial judgement and introduce false objectivity (Müller-Stein et al., 2025; Solar et al., 2014).

Sequencing favours improvement axes that condition the feasibility of others, address stability-threatening weaknesses before optimisation-oriented enhancements and reduce misalignment between dimensions at comparable maturity levels. Governance feasibility is explicitly considered: axes requiring limited formal coordination are prioritised earlier, while initiatives implying sustained governance overhead are deferred until organisational capacity increases (Pratama et al., 2018). Together, these rules ensure that prioritisation remains transparent, reproducible, and SME-compatible while preserving managerial discretion.

## 6.3. SME-Feasible Progression Patterns

Applying the roadmap logic yields progression patterns rather than predefined action plans. These patterns express how SMEs may sequence capability reinforcement incrementally while respecting diagnosed maturity states and organisational constraints. Not all dimensions are expected to progress simultaneously, and advancement in one area does not imply immediate movement in others, reflecting empirical observations that SME evolution is often episodic and opportunity-driven rather than centrally orchestrated (Aditya Rahman et al., 2019; Bohórquez & Herrera, 2022).

Importantly, the roadmap preserves strict artefact separation. It neither reinterprets diagnostic results nor embeds solutions within progression phases. Instead, it provides a disciplined scaffold that supports deliberation on priorities, trade-offs, and sequencing in light of organisational context (Ioakeimidou et al., 2025). By remaining non-prescriptive and capability-oriented, the roadmap supports reuse across SME contexts while completing the assessment cycle from diagnosis to structured progression reasoning.

## 6.4. Scope and Limits of the Roadmap Approach

The roadmap approach is intentionally scoped to support structured reasoning about progression rather than to prescribe implementation choices. Prior research on maturity model design cautions against embedding specific actions, technological solutions, or organisational arrangements within assessment artefacts, as such prescriptions tend to conflate diagnosis with transformation planning and reduce contextual adaptability (Müller-Stein et al., 2025; Knoflach et al., 2025). Accordingly, the proposed roadmap does not specify timelines, resource allocations, or tool selections, as these decisions depend on strategic, sectoral, and organisational factors that lie beyond the scope of maturity assessment.

In addition, the roadmap does not assume linear or uniform progression across dimensions. Empirical studies of SME data initiatives indicate that capability development is frequently episodic, uneven, and opportunity-driven, with periods of stabilisation, regression, or selective advancement across dimensions (Aditya Rahman et al., 2019; Limpeeticharoenchot et al., 2022). Treating such trajectories as analytically valid outcomes avoids normative bias and preserves the diagnostic integrity of the framework. By explicitly delimiting its scope, the roadmap functions as a decision-support artefact that enhances the quality of managerial deliberation without replacing contextual strategy formulation or project-level decision-making (Ioakeimidou et al., 2025).

# 7. Discussion

## 7.1. Methodological Contributions and Academic Implications

This paper contributes to the data maturity literature at a methodological level by re-conceptualising data maturity assessment as a set of interrelated but separable artefacts—evaluation grid, maturity levels, diagnostic method, and roadmap logic—each serving a distinct analytical purpose (Knoflach et al., 2025; Müller-Stein et al., 2025). This decomposition directly addresses recurring critiques of circularity and opacity in maturity model design, where assessment criteria, diagnostic instruments, and improvement prescriptions are often entangled (Bohórquez & Herrera, 2022; Limpeeticharoenchot et al., 2022). The paper's overall orientation is consistent with a Design Science Research (DSR) paradigm, in which the construction of useful and rigorously grounded artefacts constitutes a legitimate mode of theoretical contribution (Hevner et al., 2004; Knoflach et al., 2025).

By treating maturity as a qualitative organisational capability state, the framework aligns with design-oriented perspectives that position maturity models as sense-making devices rather than measurement or benchmarking instruments (Knoflach et al., 2025; Spruit & Pietzka, 2015). The explicit rejection of scoring, aggregation, and benchmarking responds to well-documented methodological concerns regarding false precision and interpretive distortion in maturity assessment (Papazoglou et al., 2024; Yigit Ozkan & Spruit, 2020).

A further contribution lies in the explicit calibration of abstraction to SME contexts. Dimensions and maturity levels are designed to remain independent of enterprise-scale formality, technological sophistication, or role specialisation, thereby challenging implicit size biases present in many existing models while preserving analytical legitimacy (Aditya Rahman et al., 2019; Pratama et al., 2018).

A further contribution lies in treating interpretation and roadmap logic as distinct artefacts requiring independent justification, rather than as implicit stages collapsed into assessment structures as in many existing models (Bohórquez & Herrera, 2022; Limpeeticharoenchot et al., 2022). This articulation reinforces the view of maturity assessment as a sense-making process rather than a measurement exercise (Spruit & Pietzka, 2015).

## 7.2. Managerial Relevance for SMEs

Although methodological in nature, the framework has clear managerial relevance for SMEs. It enables reflective diagnosis of data maturity without requiring extensive data collection, formal audits, or specialised analytical expertise (Aditya Rahman et al., 2019; Solar et al., 2014). The emphasis on pattern-based interpretation and non-compensatory logic helps avoid misleading conclusions based on isolated strengths, while the abstraction of improvement axes supports strategic deliberation without premature commitment to specific solutions or investments (Amaral & Peças, 2021).

The roadmap approach further preserves managerial discretion by structuring prioritisation and sequencing without prescribing actions, accommodating the heterogeneity of SME strategies, markets, and resource constraints (Pratama et al., 2018; Limpeeticharoenchot et al., 2022).

Combined, these features lower the dependency on external consulting support frequently identified as a barrier to SME uptake (Aditya Rahman et al., 2019; Limpeeticharoenchot et al., 2022), positioning maturity assessment as an ongoing managerial practice rather than a one-off audit (Solar et al., 2014; Amaral & Peças, 2021).

## 7.3. Limitations and Boundary Conditions

The limitations discussed below should be understood as deliberate boundary conditions arising from the methodological positioning of the framework rather than as shortcomings to be addressed through incremental extension.

Several limitations should be acknowledged. First, while the framework includes an explicit illustrative application logic intended to clarify its practical use in SME contexts, it has not been empirically validated through case studies or longitudinal application. Although grounded in established methodological and empirical literature, future research is required to assess its robustness, usability, and interpretive consistency across diverse SME contexts (Amaral & Peças, 2021).

Second, the qualitative diagnostic relies on informed judgement and facilitation quality. Although explicit interpretive rules enhance transparency and consistency, results may vary depending on assessor expertise and organisational openness, reflecting a trade-off inherent to interpretive approaches (Ioakeimidou et al., 2025).

Finally, the framework is intentionally generic and does not account for sector-specific regulatory constraints, data intensity variations, or strategic orientations. Such factors should be addressed through contextual instantiation rather than modification of the core artefacts themselves (Knoflach et al., 2025; Ioakeimidou et al., 2025).

## 8. Conclusion

This paper addressed the methodological challenges faced by SMEs seeking to assess data maturity in contexts characterised by limited resources, informal governance structures, and incremental capability development. A critical review of existing data and analytics maturity models highlighted recurring limitations—most notably enterprise bias, formalisation assumptions, scoring-driven diagnostics, and artefact circularity—that undermine their applicability in SME settings (Spruit & Pietzka, 2015; Limpeeticharoenchot et al., 2022; Al-Sai et al., 2023).

In response, the paper proposed a framework composed of four separable artefacts — evaluation grid, generic maturity levels, qualitative diagnostic method, and roadmap logic — that jointly address these limitations by treating maturity as an organisational capability state and by keeping assessment, interpretation, and progression reasoning methodologically distinct (Knoflach et al., 2025; Yigit Ozkan & Spruit, 2020).

The contribution of this work is therefore methodological rather than empirical. It reframes data maturity assessment as an interpretive, sense-making process that supports structured managerial deliberation without relying on scoring, optimisation, or benchmarking mechanisms, while remaining feasible for SME self-assessment (Aditya Rahman et al., 2019; Pratama et al., 2018; Solar et al., 2014). By formalising the articulation between diagnostic interpretation and roadmap logic, the framework provides a disciplined alternative to enterprise-centric maturity models while preserving analytical transparency and contextual adaptability.

Future research should empirically apply the proposed framework across diverse SME contexts to assess its usability, interpretive consistency, and practical relevance, including through longitudinal studies examining capability progression over time (Amaral & Peças, 2021; Ioakeimidou et al., 2025). Further work may also explore contextual instantiations addressing sectoral, regulatory, or data-intensity differences, provided that the integrity of the core artefacts and their methodological separation is preserved.

## References

Aditya Rahman, A., Gusman Dharma, P., Mohamad Fatchur, R., Nala Freedrikson, A., Pranata Ari, B., & Ruldeviyani, Y. (2019). Master Data Management Maturity Assessment: A Case Study of A Pasar Rebo Public Hospital. *2019 International Conference on Advanced Computer Science and Information Systems (ICACSIS)*, 497–504. https://doi.org/10.1109/ICACSIS47736.2019.8979656

Al-Sai, Z. A., Husin, M. H., Syed-Mohamad, S. M., Abdullah, R., Zitar, R. A., Abualigah, L., & Gandomi, A. H. (2023). Big Data Maturity Assessment Models: A Systematic Literature Review. *Big Data and Cognitive Computing*, *7*(1), 2. https://doi.org/10.3390/bdcc7010002

Amaral, A., & Peças, P. (2021). A Framework for Assessing Manufacturing SMEs Industry 4.0 Maturity. *Applied Sciences*, *11*(13), 6127. https://doi.org/10.3390/app11136127

Bohórquez, J. H. Á., & Herrera, R. de J. G. (2022). Proposal and validation of an industry 4.0 maturity model for SMEs. *Journal of Industrial Engineering and Management*, *15*(3), 433–454. https://doi.org/10.3926/jiem.3673

CMMI Institute. (2014). Data Management Maturity (DMM) Model, Version 1.0. ISACA.

DAMA International. (2017). DAMA-DMBOK: Data Management Body of Knowledge (2nd ed.). Technics Publications.

Häring, K., Pimentel, C., & Teixeira, L. (2023). Industry 4.0 Implementation in Small- and Medium-Sized Enterprises: Recommendations Extracted from a Systematic Literature Review with a Focus on Maturity Models. *Logistics*, *7*(4), 99. https://doi.org/10.3390/logistics7040099

Hevner, A. R., March, S. T., Park, J., & Ram, S. (2004). Design science in information systems research. *MIS Q.*, *28*(1), 75–105.

Ioakeimidou, D., Chatzoudes, D., & Chatzoglou, P. (2025). Assessing data analytics maturity: Proposing a new measurement scale. *Journal of Business Analytics*, *8*(1), 55–69. https://doi.org/10.1080/2573234X.2024.2439990

Knoflach, L., Shao, L., & Ullrich, T. (2025). A Comprehensive Data Maturity Model for Data Pre-Analysis. *Data (Basel)*, *10*(4), 55-. https://doi.org/10.3390/data10040055

Krulčić, E., Doboviček, S., Pavletić, D., & Čabrijan, I. (2025). A Dynamic Assessment of Digital Maturity in Industrial SMEs: An Adaptive AHP-Based Digital Maturity Model (DMM)with Customizable Weighting and Multidimensional Classification (DAMA-AHP). *Technologies*, *13*(7), 282. https://doi.org/10.3390/technologies13070282

Limpeeticharoenchot, S., Cooharojananone, N., Chavarnakul, T., Charoenruk, N., & Atchariyachanvanich, K. (2022). Adaptive big data maturity model using latent class analysis for small and medium businesses in Thailand. *Expert Systems with Applications*, *206*, 117965. https://doi.org/10.1016/j.eswa.2022.117965

Mick, M. M. A. P., Kovaleski, J. L., Mick, R. L., & Chiroli, D. M. de G. (2024). Developing a Sustainable Digital Transformation Roadmap for SMEs: Integrating Digital Maturity and Strategic Alignment. *Sustainability*, *16*(20), 8745. https://doi.org/10.3390/su16208745

Mittal, S., Romero, D., & Wuest, T. (2018). Towards a Smart Manufacturing Maturity Model for SMEs (SM3E). In I. Moon, G. M. Lee, J. Park, D. Kiritsis, & G. von Cieminski (Eds.), *Advances in Production Management Systems. Smart Manufacturing for Industry 4.0* (pp. 155–163). Springer International Publishing. https://doi.org/10.1007/978-3-319-99707-0_20

Müller-Stein, L. F., Vogt, T.-O., & Jochem, R. (2025). *A Maturity Model For The Application Of Big Data Analytics In Manufacturing SMEs*. 674–688. https://doi.org/10.15488/18909

Papazoglou, M. P., Krämer, B. J., Núñez Ariño, M. J., & Elgammal, A. (2024). Technology Roadmap for Resilient Smart Manufacturing Ecosystems. *2024 IEEE International Conference on Engineering, Technology, and Innovation (ICE/ITMC)*, 1–9. https://doi.org/10.1109/ICE/ITMC61926.2024.10794325

Pratama, F. G., Astana, S., Yudhoatmojo, S. B., & Nizar Hidayanto, A. (2018). Master Data Management Maturity Assessment: A Case Study of Organization in Ministry of Education and Culture. *2018 International Conference on Computer, Control, Informatics and Its Applications (IC3INA)*, 1–6. https://doi.org/10.1109/IC3INA.2018.8629524

Qin, J., & Xu, J. (2025). Research on the construction and empirical study of enterprise data governance maturity model based on combination weighting method. *Aslib Journal of Information Management*, 1–32. https://doi.org/10.1108/AJIM-10-2024-0844

Solar, M., Daniels, F., & Lopez, R. (2014). Automatic Generation of Roadmaps for Open Data. In *Electronic Government and Electronic Participation* (pp. 95–105). IOS Press. https://doi.org/10.3233/978-1-61499-429-9-95

Spruit, M., & Pietzka, K. (2015). MD3M: The master data management maturity model. *Computers in Human Behavior*, *51*, 1068–1076. https://doi.org/10.1016/j.chb.2014.09.030

Viloria-Núñez, C., Vázquez, F. J., & Fernández-Márquez, C. M. (2022). A review of the digital transformation maturity models for SMEs in search of a self-assessment. *2022 IEEE ANDESCON*, 1–6. https://doi.org/10.1109/ANDESCON56260.2022.9989889

Yigit Ozkan, B., & Spruit, M. (2020). Addressing SME Characteristics for Designing Information Security Maturity Models. In N. Clarke & S. Furnell (Eds.), *Human Aspects of Information Security and Assurance* (pp. 161–174). Springer International Publishing. https://doi.org/10.1007/978-3-030-57404-8_13

# Annexe A. — Analytical Categorization of Reviewed Data Maturity Models

This appendix provides a structured overview of the data maturity models reviewed in this study, categorized according to the main methodological limitations identified in Section 2.1. Its purpose is to make explicit the analytical basis underlying the critical comparison presented in the paper, by mapping each model against recurring sources of conceptual and diagnostic bias. The annex does not introduce additional evaluation criteria, but documents how existing models diverge in their underlying assumptions, scope, and operationalization.

| Model (source) | Primary analytical focus | Diagnostic logic | Methodological limitation illustrated | SME-specific risk |
| --- | --- | --- | --- | --- |
| **Bohórquez, J. H. Á., & Herrera, R. de J. G. (2022).** | Enterprise-wide data governance capability | Indicator system with expert-based and entropy-based weighting; aggregated maturity score | Quantification bias; enterprise bias | False sense of precision; over-formalized diagnosis misaligned with informal or hybrid SME practices |
| **CMMI-DMM (CMMI Institute, 2014); DAMA-DMBOK (DAMA International, 2017)** | Enterprise-wide data management capabilities; process and governance maturity | Indicator-heavy capability framework with staged maturity levels and extensive documentation expectations | Enterprise bias; formalisation bias; diagnostic burden | Infeasible documentation requirements for SMEs; capability assessment anchored in formal governance structures typically absent in smaller firms |
| **Mittal, S., Romero, D., & Wuest, T. (2018)** | Data governance structures and processes | Extensive multi-level indicator framework; survey-based evaluation | Diagnostic burden; formalisation bias | Low feasibility due to survey length and required documentation; underestimation of tacit practices |
| **Yigit Ozkan, B., & Spruit, M. (2020)** | Progressive capability development | Stage-based maturity levels derived from predefined process expectations | Formalisation bias; artefact circularity | Implicit prescription embedded in diagnosis; limited recognition of non-linear or |
| | | | | selective SME trajectories |
| **Qin, J., & Xu, J. (2025)** | Measurement of governance effectiveness | Weighted scoring and composite indices based on governance dimensions | Quantification bias; enterprise bias | Aggregated scores obscure local weaknesses; prioritization logic unsuitable for resource-constrained SMEs |